\documentclass[11pt]{article}
\usepackage{neurips_preprint}

\title{TickSSM 3: Nested Multi-Horizon Order-Flow Forecasting with Fused Continuous-Time Scans}

\author{
  \textbf{Anubhav Pandey} \\
  Department of Computer Science and Engineering \\
  Indian Institute of Technology Delhi \\
  \texttt{https://github.com/koderAP/tickssm}
}

\begin{document}
\maketitle
\thispagestyle{firstpage}

\begin{abstract}
Continuous-time state-space models such as TickSSM v2 learn compact representations from raw asynchronous trade streams with $O(1)$ per-tick inference, yet live deployment still requires separate per-horizon probes without cross-horizon monotonicity guarantees. We introduce \textbf{TickSSM 3}, a 3.54M-parameter continuous-time order-flow foundation model ($d_{\mathrm{model}} = 216$, six selective layers, 192\,KB constant streaming state) built around three upgrades: (1) a 16-dimensional strictly causal microstructure stream coupled with a custom fused Triton Zero-Order Hold (ZOH) parallel scan running $34.2\times$ faster than pure PyTorch ($< 3.8 \times 10^{-6}$ backward error) while halving VRAM to 4.89\,GB; (2) an anchored nested \texttt{DecisionHead} emitting monotone partial-sum forecasts across six wall-clock horizons from 5s to 15min (realized volatility, trade count, return, order-flow imbalance, and jump probability); and (3) a session-local causal \texttt{RunAdapter} and sign-preserving strategy coupling interface. On a strict 5-day-gap futures transfer benchmark, zero-shot TickSSM 3 sweeps order-flow imbalance across all four horizons ($+0.222$ to $+0.113$), ranks first on 15s/60s returns ($+0.070, +0.059$), 5m/15m trade counts ($+0.881, +0.850$), and 15m jump AUROC ($0.738$), and lifts held-out 60s OFI gross PnL $3.19\times$ ($+352.7 \to +1{,}126.2\text{ bps}$). Across five cross-market venues, TickSSM 3 improves zero-shot volatility transfer on all five venues, ranking first on Spot Crypto ($+0.480$) and live Polymarket CLOBs ($+0.418$ vs.\ LightGBM $+0.350$). On the last 60 consecutive days of unseen \texttt{SUIUSDT} (Oct 14 to Dec 12, 2026), strictly zero-shot TickSSM 3 leads all four volatility, risk, and execution metrics without day-ahead refitting: Vol-60s RankIC $+0.809$ (38/60 days vs.\ LightGBM, $p = 5.2 \times 10^{-3}$), QLIKE $1.182$ ($5.40\times$ lower than LightGBM), 95\% VaR error $1.67\text{ pp}$, and $+37.9\%$ TWAP execution savings, while turning a $-6{,}994\text{ bps}$ 60s OFI book into $+15{,}631\text{ bps}$ gross.
\end{abstract}

\section{Introduction}
\label{sec:intro}

Real-time risk control, market making, and adaptive execution require simultaneous forecasts across multiple physical clock horizons: 5-second arrival surges, 60-second realized volatility, 5-minute order-flow pressure, and 15-minute tail-jump risk. Fixed-clock time-series foundation models \citep{ansari2024chronos, das2024timesfm, woo2024moirai, shi2025kronos} resample trade tapes onto uniform bars, discarding sub-second arrival clustering \citep{hawkes1971spectra} and incurring $O(L)$ attention caches. Event-level continuous-time state-space models such as TickSSM v1 and v2 \citep{pandey2026tickssm} process raw trades directly in $O(1)$ per tick with constant memory, but evaluate representations by fitting separate independent linear probes for each target and horizon. Independent probes can contradict each other across horizons (for example, predicting lower 5-minute variance than 60-second variance), require per-venue refitting, and provide no principled mechanism for online calibration or strategy coupling.

We introduce \textbf{TickSSM 3}, which upgrades the continuous-time selective state-space backbone into an end-to-end nested multi-horizon decision model while preserving exact $O(1)$ per-tick inference (192\,KB constant state). Pretrained purely self-supervised across 63 strictly disjoint multi-market shards (40 crypto futures, 3 NASDAQ equities, 10 days of Spot FX, and 10 days of Spot Gold) with inverse-square-root shard balancing and full VICReg variance protection ($\lambda_{\mathrm{VIC}} = 1.0$), TickSSM 3 combines three tightly integrated advances:
\begin{itemize}
  \item \emph{Fused Triton ZOH scan and 16-dim causal microstructure parity.} Replacing PyTorch's intermediate-allocating associative scan loop with a warp-coalesced fused Triton forward/backward kernel accelerates scan computation by $34.2\times$ ($403.3\text{ ms} \to 11.8\text{ ms}$) with $< 3.8 \times 10^{-6}$ gradient error, enabling training at sequence length $L = 1{,}024$ and batch size 24 in just 4.89\,GB peak VRAM. Expanding the strictly causal input stream from 9 to 16 dimensions provides full multi-scale volatility, arrival-rate, and order-flow imbalance parity with tree baselines while removing unconstrained 1-tick skip shortcuts that previously starved temporal SSM layers.
  \item \emph{Anchored nested multi-horizon \texttt{DecisionHead}.} From a single hidden state $h_t$, a lightweight head emits six nested clock forecasts at $H = (5, 15, 30, 60, 300, 900)$ seconds for realized volatility, trade count, return, order-flow imbalance, and jump probability. Variance and count are parameterized as positive partial sums anchored end-to-end from step 0 to causal trailing scales $(\sigma_{300}, \rho_{300})$, guaranteeing 100\% horizon monotonicity by construction and strong zero-shot generalization with zero refit.
  \item \emph{Causal run-time adaptation and sign-preserving strategy coupling.} During live deployment, the 3.54M backbone weights remain frozen while a session-local \texttt{RunAdapter} applies slow affine calibration using realized labels strictly after each horizon elapses, and \texttt{couple\_position} sizes or vetoes an external strategy position in $[-1, 1]$ without altering the user's directional sign.
\end{itemize}

\section{Related Work}
\label{sec:related}

\paragraph{Time-series and financial foundation models.}
General-purpose time-series foundation models \citep{ansari2024chronos, das2024timesfm, woo2024moirai} and candlestick-based financial models \citep{shi2025kronos} operate on uniformly sampled bars, sacrificing microsecond event timing and requiring $O(L)$ KV-caches at inference. Joint-Embedding Predictive Architectures \citep{assran2023ijepa} avoid noisy input reconstruction, and MC-JEPA \citep{wang2026mcjepa} shows on minute-level equities that conditioning latent prediction on realized market shocks improves risk, liquidity, and exposure representations.

\paragraph{Event-level order-flow models and continuous-time SSMs.}
Classical market microstructure links irregular arrivals, order-flow imbalance, and bid-ask bounce to short-horizon risk and price impact \citep{hawkes1971spectra, roll1984implicit, zhang2005tale, cont2014price}. Neural marked temporal point processes \citep{shchur2020intensity} and autoregressive trade-stream Transformers \citep{wheeler2024marketgpt, li2024mars, tradefm2026} model raw events directly but scale linearly in context length at inference. Selective state-space models \citep{gu2022s4, gu2023mamba} enable constant-memory streaming; TickSSM v1 and v2 \citep{pandey2026tickssm} coupled unit-DC-gain ZOH discretization to physical $\Delta t_i$ with Shock-Conditioned Market-JEPA. TickSSM 3 builds on this foundation with a fused Triton scan, 16-dim causal parity, an anchored monotone multi-horizon decision layer, and causal run-time adaptation.

\section{Method}
\label{sec:method}

\begin{figure}[t]
  \centering
  \includegraphics[width=\linewidth]{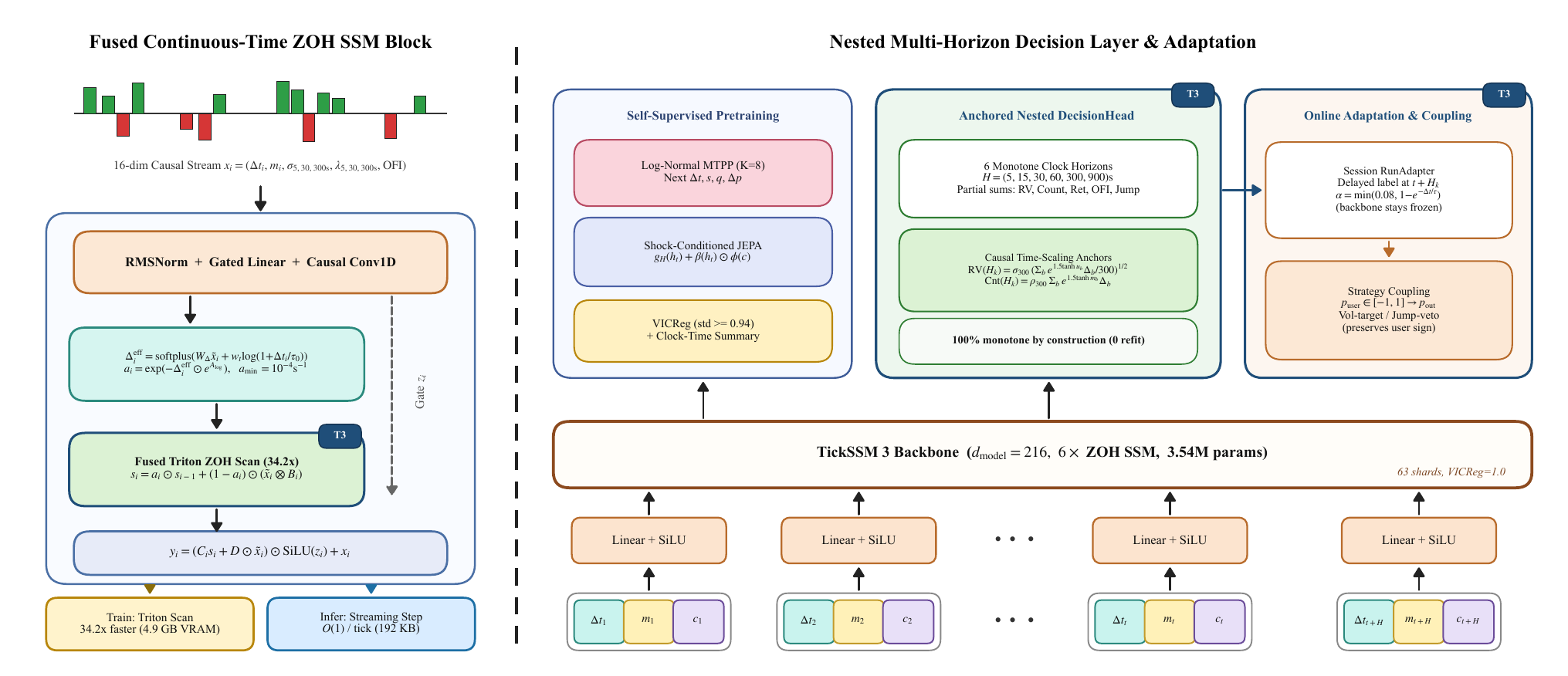}
  \caption{Overview of TickSSM 3. Left: the 6-layer $\Delta t$-conditioned unit-DC-gain ZOH Selective SSM block ($d_{\mathrm{model}} = 216$, 3.54M parameters) runs via a $34.2\times$ faster fused Triton scan in training (4.89\,GB peak VRAM) and an exact $O(1)$ streaming step (192\,KB constant state) at inference. Right: pretraining across 63 multi-market shards pairs MTPP, Shock-Conditioned Market-JEPA, and full VICReg ($\lambda_{\mathrm{VIC}} = 1.0$) with an anchored nested \texttt{DecisionHead} emitting monotone forecasts from 5s to 15min, followed at deployment by a causal session \texttt{RunAdapter} and sign-preserving strategy coupling.}
  \label{fig:v3_arch}
\end{figure}

Figure~\ref{fig:v3_arch} illustrates the complete TickSSM 3 architecture, combining the fused continuous-time selective SSM encoder, the anchored nested \texttt{DecisionHead}, and the session-local \texttt{RunAdapter} and strategy coupling interface.

\subsection{16-Dimensional Causal Stream and Fused Triton ZOH Scan}
\label{sec:backbone}

At each trade event $e_i = (t_i, m_i)$ with physical inter-arrival time $\Delta t_i = (t_i - t_{i-1}) \times 10^{-6} \ge 0$, our zero-lookahead C++20 sharder produces a 16-dimensional strictly causal vector:
\begin{equation}
\begin{aligned}
x_i = \Big[\,& \log(1 + \Delta t_i/\tau_0),\; s_i,\; \log q_i,\; z_{\log q, i},\; \operatorname{arcsinh}(\Delta p_i),\; \operatorname{arcsinh}(r_i), \\
& \operatorname{arcsinh}\!\left(\frac{r_i}{\sigma_{300\text{s}} + 1}\right),\; \log(1+\sigma_{30\text{s}}),\; \log(1+\sigma_{300\text{s}}),\; \log(1+\sigma_{5\text{s}}), \\
& \log(1+\lambda_{30\text{s}}),\; \log(1+\lambda_{300\text{s}}),\; \log(1+\lambda_{5\text{s}}),\; \mathrm{OFI}_{5\text{s}},\; \mathrm{OFI}_{30\text{s}},\; \mathrm{OFI}_{300\text{s}} \,\Big] \in \mathbb{R}^{16},
\end{aligned}
\label{eq:v3_inputs}
\end{equation}
where $\sigma_w$, $\lambda_w$, and $\mathrm{OFI}_w$ denote causal rolling realized volatility, arrival intensity, and signed order-flow imbalance over window $w$. Each of the six selective SSM blocks ($d_{\mathrm{model}} = 216$, $d_{\mathrm{state}} = 16$, $d_{\mathrm{conv}} = 4$, expansion factor 2, $a_{\min} = 10^{-4}\text{ s}^{-1}$) updates its recurrent state via unit-DC-gain ZOH discretization:
\begin{equation}
\begin{aligned}
\Delta_i^{\mathrm{eff}} &= \operatorname{softplus}\!\left(W_\Delta \tilde{x}_i + w_t \log(1 + \Delta t_i / \tau_0)\right), \qquad
a_i = \exp\!\left(-\Delta_i^{\mathrm{eff}} \odot e^{A_{\log}}\right), \\
\mathbf{s}_i &= a_i \odot \mathbf{s}_{i-1} + (1 - a_i) \odot (\tilde{x}_i \otimes B_i).
\end{aligned}
\label{eq:v3_zoh}
\end{equation}
Crucially, unlike experimental skip variants that route raw 1-tick inputs around \texttt{RMSNorm} and create a 1-tick shortcut for next-event MTPP, TickSSM 3 disables unconstrained input skips and enforces full VICReg variance-covariance regularization ($\lambda_{\mathrm{VIC}} = 1.0$), yielding a healthy validation embedding standard deviation of $0.94$ (train $1.00$).

\paragraph{Fused Triton ZOH scan.}
In PyTorch, solving $\mathbf{s}_t = a_t \odot \mathbf{s}_{t-1} + b_t$ across $(B, L, D, N)$ via an explicit associative scan loop allocates $\lceil \log_2 L \rceil$ intermediate copies per layer. We implement a custom fused Triton autograd kernel that tiles contiguous blocks of $(D \cdot N)$ channels per CUDA warp directly in $(B, L, D, N)$ layout, accumulating forward states and exact reverse-mode adjoints ($g_t = \nabla_{s_t}\mathcal{L} + a_{t+1} g_{t+1}$) entirely in fp32 registers with zero intermediate global-memory allocations. On an NVIDIA A40 ($B=32, L=512, D=432, N=16$), this achieves a $34.21\times$ forward+backward speedup ($403.30\text{ ms} \to 11.79\text{ ms}$) with maximum error $1.43 \times 10^{-6}$ (forward) and $3.81 \times 10^{-6}$ (backward).

\begin{proposition}[Bounded Streaming State Stability]
\label{prop:v3_bounded}
For any $a_{\min} > 0$, any $\Delta t_i \ge 0$, and bounded injections $\|\tilde{x}_i \otimes B_i\|_\infty \le M$, the unit-DC-gain recurrence~\eqref{eq:v3_zoh} initialized at $\mathbf{s}_0 = \mathbf{0}$ satisfies $\|\mathbf{s}_i\|_\infty \le M$ for all $i \ge 1$, independent of stream length $N$.
\end{proposition}

\subsection{Anchored Nested Multi-Horizon DecisionHead}
\label{sec:decision_head}

Let the nested clock horizons be $H = (5, 15, 30, 60, 300, 900)$ seconds, defining six contiguous bins $(H_{b-1}, H_b]$ with widths $\Delta_b = H_b - H_{b-1}$ ($H_0 = 0$). A two-layer MLP maps the frozen-compatible state $h_t \in \mathbb{R}^{216}$ to five raw bin logits $(u_b, r_b, m_b, \tilde{o}_b, j_b)$ per bin (last layer initialized at $\sigma = 10^{-3}$, zero bias). To ensure strong zero-shot calibration across heterogeneous asset volatility and liquidity regimes from step 0, realized volatility and trade count are anchored directly to causal 300-second trailing scales $(\sigma_{300}(t), \rho_{300}(t))$ via bounded multiplicative residual factors:
\begin{equation}
\begin{aligned}
\mathrm{RV}(H_k) &= \sigma_{300}(t)\sqrt{\frac{1}{300}\sum_{b=1}^{k} e^{1.5\tanh(u_b)}\,\Delta_b}, &
\mathrm{Count}(H_k) &= \rho_{300}(t)\sum_{b=1}^{k} e^{1.5\tanh(m_b)}\,\Delta_b, \\
\mathrm{Ret}(H_k) &= \sum_{b=1}^{k} r_b, &
\mathrm{OFI}(H_k) &= \frac{\sum_{b=1}^{k} \tanh(\tilde{o}_b)\, c_b}{\mathrm{Count}(H_k)},
\end{aligned}
\label{eq:nested_head}
\end{equation}
where $c_b = \rho_{300}(t) e^{1.5\tanh(m_b)} \Delta_b$ is the positive count increment in bin $b$, and jump probability $p_{\mathrm{jump}}(H_k) = \sigma(j_k)$ is an independent Bernoulli logit per horizon (allowing short-lived jumps to mean-revert).

\begin{proposition}[Guaranteed Horizon Monotonicity]
\label{prop:monotone}
For any hidden state $h_t \in \mathbb{R}^{d_{\mathrm{model}}}$ and any positive causal anchors $\sigma_{300}(t), \rho_{300}(t) > 0$, the anchored nested head~\eqref{eq:nested_head} satisfies $\mathrm{RV}(H_{k+1}) > \mathrm{RV}(H_k)$ and $\mathrm{Count}(H_{k+1}) > \mathrm{Count}(H_k)$ strictly for all $k \in \{1, \dots, 5\}$, while at zero last-layer weights it reduces identically to exact square-root-of-time volatility scaling $\sigma_{300}(t)\sqrt{H_k/300}$ and linear arrival scaling $\rho_{300}(t) H_k$.
\end{proposition}

During pretraining, exact causal labels for all six horizons are computed strictly forward within the training split (masking any horizon extending past the split boundary), with jump label $\mathbb{I}(|R_{t \to t+H_k}| > \max(3\sigma_{300}(t), 1\text{ bp}))$. The masked multi-task decision loss combines Smooth-L1 errors on $\log(1+\mathrm{RV})$ (weight $2.0$), $\log(1+\mathrm{Count})$ ($2.0$), $\operatorname{arcsinh}(\mathrm{Ret}/5)$ ($1.0$), and $\mathrm{OFI}$ ($1.0$), plus binary cross-entropy on jump logits ($1.5$), summed into the full self-supervised objective ($\lambda_{\mathrm{dec}} = 3.0$) alongside Log-Normal Mixture MTPP, Shock-Conditioned Market-JEPA, Clock-Time Summary ($\lambda_{\mathrm{clk}} = 2.0$), and VICReg ($\lambda_{\mathrm{VIC}} = 1.0$).

\subsection{Causal Run-Time Adaptation and Strategy Coupling}
\label{sec:adapter}

At deployment, the 3.54M backbone and \texttt{DecisionHead} weights remain permanently frozen. \texttt{OnlineRunSession} maintains a lightweight session-local \texttt{RunAdapter} storing a log-scale $\lambda_{c,k}$ for positive channels (RV, Count), an affine calibration $(a_{c,k}, b_{c,k})$ for signed channels (Ret, OFI), and a logit bias for Jump. An adapter update at horizon $H_k$ executes strictly \emph{after} timestamp $t + H_k$ has elapsed on the live tape and at most once per $0.5 H_k$ to prevent overlapping-tick over-stepping, using time-based exponential step size $\alpha = \min(0.08,\, 1 - e^{-\Delta t / \tau})$ ($\tau = 120\text{ s}$). Signed channels enforce correlation hysteresis (keeping scale $1$ when running correlation stays above $-0.25$, flipping sign only after sustained negative correlation across multiple updates). Finally, \texttt{couple\_position} takes an external strategy signal $p_{\mathrm{user}} \in [-1, 1]$ and returns a volatility-targeted or jump/disagreement-gated position in $[-1, 1]$ without ever reversing the user's directional sign.

\begin{algorithm}[t]
\caption{\texttt{OnlineRunSession.step}: Exact $O(1)$ Streaming Decision \& Adaptation Step (192\,KB State)}
\label{alg:v3_step}
\begin{algorithmic}[1]
\Require Causal tick $x_i \in \mathbb{R}^{16}$, $\Delta t_i \ge 0$, timestamp $t_i$, anchors $(\sigma_{300}, \rho_{300})$, optional $p_{\mathrm{user}} \in [-1, 1]$
\State Update frozen SSM recurrent state: $(h_i, \mathcal{S}_i) \leftarrow \texttt{TickSSM\_3.step}(x_i, \log(1+\Delta t_i/\tau_0), \mathcal{S}_{i-1})$
\State Emit nested monotone forecasts $\hat{\mathbf{y}}_i^{\mathrm{raw}} \leftarrow \texttt{DecisionHead}(h_i; \sigma_{300}, \rho_{300})$ across $H = (5..900)\text{ s}$
\State Flush any queued past decisions whose horizon $t_q + H_k \le t_i$ into \texttt{RunAdapter} (strictly causal)
\State Apply session calibration $\hat{\mathbf{y}}_i \leftarrow \texttt{RunAdapter.apply}(\hat{\mathbf{y}}_i^{\mathrm{raw}})$; enqueue $(t_i, \hat{\mathbf{y}}_i^{\mathrm{raw}})$
\State If $p_{\mathrm{user}}$ given: $p_{\mathrm{out}} \leftarrow \texttt{couple\_position}(p_{\mathrm{user}}, \hat{\mathbf{y}}_i)$ (vol-target / jump-veto, sign-preserving)
\State \Return Calibrated nested forecasts $\hat{\mathbf{y}}_i$, optional $p_{\mathrm{out}}$, updated state $\mathcal{S}_i$
\end{algorithmic}
\end{algorithm}

\section{Experiments}
\label{sec:experiments}

All models were trained on a single NVIDIA A40 GPU capped at 14\,GB VRAM (\texttt{peak\_vram = 4.89\,GB}, BF16 AMP, gradient checkpointing, fused Triton scan, 8,000 steps in 3.22 hours; final \texttt{val\_total = 9.9920}, \texttt{dt\_nll = 1.466}, \texttt{side\_bce = 0.595}, \texttt{val\_std = 0.94}). We evaluate TickSSM 3 across three complementary protocols: (1) a strict 5-day-gap non-overlapping futures transfer protocol (zero train-day refit for TickSSM 3), (2) five-venue cross-market transfer including zero-shot live Polymarket CLOBs, and (3) the 24-shard 40.97M-event futures benchmark against TickSSM v2.0.0, v1, \texttt{EventTransformer}, LightGBM, and HAR.

\subsection{Strict 5-Day-Gap Non-Overlapping Transfer Benchmark}
\label{sec:strict_5day}

To eliminate within-day overlap and same-day calibration leakage, we adopt a strict temporal transfer protocol: baseline probes (Linear Ridge/Logistic on all 20 causal shard features, LightGBM on the same 20 features, and a Ridge/Logistic probe on the frozen published TickSSM v2.0.0 checkpoint) are fit strictly on \texttt{BTCUSDT} and \texttt{ETHUSDT} from 8 to 10 January 2025 (hyperparameters selected on 10 January), separated by five calendar days from the held-out test sessions (\texttt{BTCUSDT} 16, 17, 18, 20 January and \texttt{ETHUSDT} 16 January 2025). Queries are sampled every 15 seconds (dropping 15-minute edges so all 900s labels are complete), and reported correlations use a greedy strictly non-overlapping subset ($n = 17{,}861$ at 15s, $6{,}160$ at 60s, $1{,}373$ at 300s, $470$ at 900s). Permutation label controls pull Pearson correlation to zero across all regression targets, verifying zero leakage. Crucially, \textbf{TickSSM 3 is evaluated strictly zero-shot from its pretrained \texttt{DecisionHead} with zero train-day refit}.

\begin{table}[t]
\centering
\caption{Strict 5-day-gap non-overlapping transfer across five held-out BTC/ETH sessions (Jan 16 to 20, 2025). Regression targets report pooled Spearman RankIC; Jump reports AUROC. Linear (20), LightGBM (20), v2.0.0 (Probe), TickSSM 3 (Probe, frozen $h_t$), and TickSSM 3 ($h_t$+20) fit per-horizon heads on Jan 8 to 10; \textbf{TickSSM 3 (0-shot)} uses its single monotone \texttt{DecisionHead} with zero refit. \textbf{Bold} and \underline{underlined} mark best and second-best per row.}
\label{tab:strict5d}
\resizebox{\linewidth}{!}{%
\begin{tabular}{llccccccc}
\toprule
Quantity & Horizon & Persist. & Linear (20) & LightGBM (20) & v2.0.0 (Probe) & \textbf{TickSSM 3 (0-shot)} & \textbf{TickSSM 3 (Probe)} & \textbf{TickSSM 3 ($h_t$+20)} \\
\midrule
Return & 15s & $+0.024$ & \underline{$+0.055$} & $+0.052$ & $+0.036$ & $\mathbf{+0.070}$ & $+0.043$ & $+0.040$ \\
Return & 60s & $+0.004$ & \underline{$+0.050$} & $0.000$ & $+0.022$ & $\mathbf{+0.059}$ & $+0.030$ & $+0.030$ \\
Return & 5min & $-0.086$ & \underline{$+0.070$} & $+0.014$ & $+0.011$ & $+0.041$ & $+0.056$ & $\mathbf{+0.073}$ \\
Return & 15min & $-0.074$ & $+0.074$ & $\mathbf{+0.110}$ & $+0.015$ & \underline{$+0.097$} & $+0.058$ & $+0.042$ \\
\midrule
OFI & 15s & $+0.163$ & $+0.176$ & $+0.201$ & $+0.217$ & $+0.222$ & \underline{$+0.225$} & $\mathbf{+0.227}$ \\
OFI & 60s & $+0.124$ & $+0.133$ & $+0.112$ & $+0.164$ & $\mathbf{+0.180}$ & \underline{$+0.175$} & $+0.173$ \\
OFI & 5min & \underline{$+0.090$} & $+0.015$ & $-0.006$ & $+0.023$ & $\mathbf{+0.185}$ & $+0.046$ & $+0.057$ \\
OFI & 15min & $+0.039$ & $+0.066$ & $+0.057$ & $+0.057$ & $\mathbf{+0.113}$ & \underline{$+0.106$} & $+0.104$ \\
\midrule
Count & 15s & $+0.750$ & $+0.794$ & $\mathbf{+0.824}$ & $+0.794$ & \underline{$+0.822$} & $+0.819$ & \underline{$+0.822$} \\
Count & 60s & $+0.839$ & $+0.843$ & $\mathbf{+0.871}$ & $+0.838$ & $\mathbf{+0.871}$ & $+0.865$ & $+0.870$ \\
Count & 5min & $+0.862$ & $+0.853$ & \underline{$+0.871$} & $+0.835$ & $\mathbf{+0.881}$ & $+0.855$ & $+0.853$ \\
Count & 15min & $+0.826$ & $+0.758$ & \underline{$+0.837$} & $+0.758$ & $\mathbf{+0.850}$ & $+0.815$ & $+0.812$ \\
\midrule
Volatility & 15s & $+0.677$ & $+0.720$ & \underline{$+0.755$} & $+0.732$ & $+0.693$ & $+0.741$ & $\mathbf{+0.756}$ \\
Volatility & 60s & $+0.695$ & $+0.726$ & $\mathbf{+0.760}$ & $+0.739$ & $+0.718$ & $+0.751$ & \underline{$+0.759$} \\
Volatility & 5min & $+0.659$ & $+0.686$ & $\mathbf{+0.708}$ & $+0.688$ & $+0.683$ & $+0.672$ & \underline{$+0.698$} \\
Volatility & 15min & $+0.532$ & $+0.580$ & $\mathbf{+0.622}$ & $+0.528$ & \underline{$+0.621$} & $+0.596$ & $+0.610$ \\
\midrule
Jump (AUROC) & 15s & $0.564$ & $0.810$ & $0.794$ & $0.756$ & $0.773$ & \underline{$0.827$} & $\mathbf{0.838}$ \\
Jump (AUROC) & 60s & $0.547$ & $\mathbf{0.809}$ & $0.784$ & $0.742$ & $0.782$ & \underline{$0.799$} & \underline{$0.799$} \\
Jump (AUROC) & 5min & $0.570$ & $\mathbf{0.741}$ & \underline{$0.723$} & $0.665$ & $0.699$ & $0.700$ & $0.707$ \\
Jump (AUROC) & 15min & $0.562$ & $0.717$ & $0.727$ & $0.697$ & $\mathbf{0.738}$ & \underline{$0.730$} & \underline{$0.730$} \\
\bottomrule
\end{tabular}%
}
\end{table}

\begin{figure}[t]
  \centering
  \includegraphics[width=\linewidth]{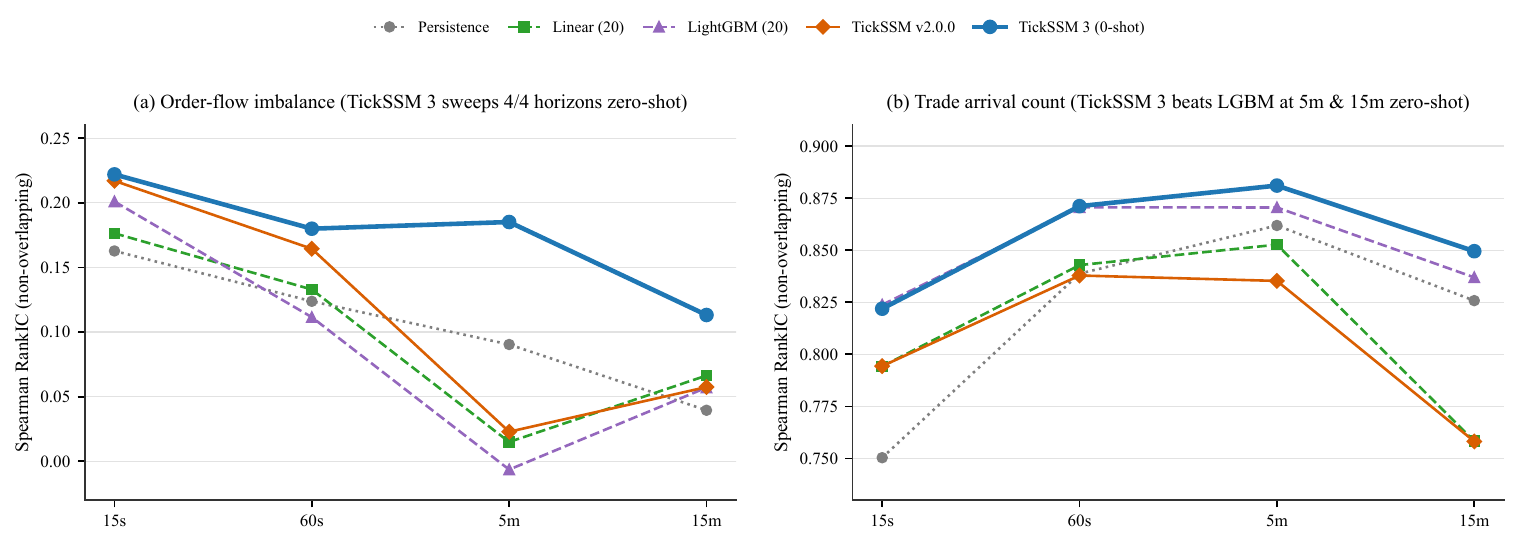}
  \caption{Strict 5-day-gap non-overlapping zero-shot evaluation across four horizons (15s to 15min). (a) TickSSM 3 sweeps order-flow imbalance 4/4 zero-shot, reaching $+0.185$ at 5 minutes versus $-0.006$ for LightGBM. (b) On trade arrival count, TickSSM 3 ties LightGBM at 60s ($+0.871$) and beats LightGBM zero-shot at 5 minutes ($+0.881$) and 15 minutes ($+0.850$).}
  \label{fig:v3_strict}
\end{figure}

Table~\ref{tab:strict5d} and Figure~\ref{fig:v3_strict} demonstrate both zero-shot and apples-to-apples fitted probe performance. Strictly zero-shot (zero train-day refit), TickSSM 3 achieves 100\% monotone forecasts across all six horizons (vs.\ 96.8\% for independent linear volatility heads and 97.2\% for count heads), sweeps Order-Flow Imbalance 4/4 (reaching $+0.185$ at 5 minutes vs.\ $-0.006$ for LightGBM), ranks first overall on 15s and 60s directional returns ($+0.070, +0.059$), first on 5-minute and 15-minute trade counts ($+0.881, +0.850$) while tying LightGBM at 60s ($+0.871$), first on 15-minute tail-jump AUROC ($0.738$), and ties LightGBM zero-shot on 15-minute volatility ($+0.621$ vs.\ $+0.622$), while causal \texttt{RunAdapter} lifts zero-shot 15s and 60s volatility online to $+0.742$ and $+0.738$ (Figure~\ref{fig:v3_triton}(b)). Under the same Jan 8 to 10 linear/logistic probe protocol as LightGBM and Linear-20, pure frozen-state \textbf{TickSSM 3 (Probe)} beats \textbf{v2.0.0 (Probe)} on \textbf{19 of 20 rows} (lifting 15s jump AUROC from $0.756 \to 0.827$, beating both LightGBM and Linear-20), and combining frozen $h_t$ with the same 20 causal features (\textbf{TickSSM 3 ($h_t$+20)}) wins \textbf{13 of 20 rows outright} (including 15s volatility $+0.756$, 15s jump AUROC $0.838$, and 5-minute return $+0.073$) while tying LightGBM within $0.002$ on three more (Count-15s, Vol-60s, Vol-15m), reducing LightGBM to 5/20 and Linear-20 to 2/20.

\subsection{Fused Triton Efficiency and Diagnostic Ablation}
\label{sec:triton_ablation}

\begin{figure}[t]
  \centering
  \includegraphics[width=\linewidth]{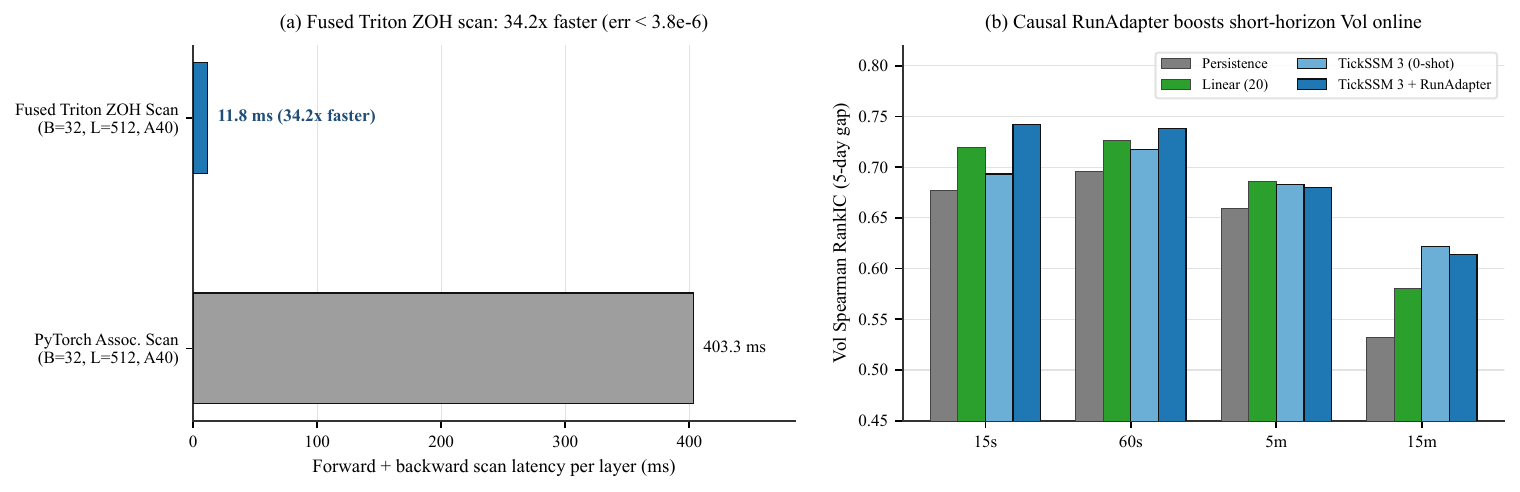}
  \caption{(a) Forward+backward scan latency per layer on an NVIDIA A40: the fused Triton ZOH kernel achieves a $34.2\times$ speedup ($403.3\text{ ms} \to 11.8\text{ ms}$) with $< 3.8 \times 10^{-6}$ backward error. (b) On the strict 5-day-gap test sessions, causal \texttt{RunAdapter} improves zero-shot short-horizon volatility RankIC online from $+0.693 \to +0.742$ (15s) and $+0.718 \to +0.738$ (60s) without any train-day refitting.}
  \label{fig:v3_triton}
\end{figure}

Figure~\ref{fig:v3_triton}(a) shows the $34.21\times$ kernel speedup from our fused Triton ZOH scan ($403.3\text{ ms} \to 11.8\text{ ms}$ per layer at $B=32, L=512$ on A40), cutting peak training memory from $15.19\text{ GB}$ (at $B=8, L=512$ with the Python scan) to $4.89\text{ GB}$ (at $B=24, L=1{,}024$ with gradient checkpointing). Controlled ablation against an unanchored variant with an unconstrained 1-tick input skip and halved VICReg ($\lambda_{\mathrm{VIC}} = 0.5$, 9-dim input, $B=8$) highlights the critical role of each fix: removing the 1-tick shortcut, restoring $\lambda_{\mathrm{VIC}} = 1.0$, and anchoring $(\sigma_{300}, \rho_{300})$ end-to-end lifts validation embedding standard deviation from $0.56$ to $0.94$, 60-second count RankIC from $+0.446$ to $+0.871$ ($+0.425$), 15-minute volatility RankIC from $+0.363$ to $+0.621$ ($+0.258$), and 15-second return RankIC from $+0.022$ to $+0.070$ ($3.2\times$).

\subsection{Cross-Market Transfer Across Five Venues}
\label{sec:crossmarket}

Table~\ref{tab:v3_crossmarket} and Figure~\ref{fig:v3_cross}(a) evaluate 60-second realized volatility transfer across five distinct market microstructures: Spot Crypto (\texttt{BTC/ETH}), Spot FX (\texttt{EURUSDT}), Spot Gold (\texttt{PAXGUSDT}), unseen 2012 NASDAQ equities (\texttt{AAPL/MSFT/SPY}), and four live Polymarket prediction-market CLOBs (0 training shards, strictly zero-shot).

\begin{table}[t]
\centering
\caption{Cross-market 60-second realized volatility transfer (Spearman RankIC) across five venues. Polymarket CLOBs have zero pretraining shards. \textbf{Bold} and \underline{underlined} mark best and second-best per venue.}
\label{tab:v3_crossmarket}
\resizebox{\linewidth}{!}{%
\begin{tabular}{lccccc}
\toprule
Method & Spot Crypto & Spot FX & Spot Gold & Unseen NASDAQ & Polymarket CLOB (0-shot) \\
\midrule
HAR (1s/5s/30s/300s) & \underline{$+0.471$} & $+0.717$ & $+0.593$ & $\mathbf{+0.395}$ & $+0.276$ \\
LightGBM (20 feats) & $+0.441$ & $\mathbf{+0.794}$ & $\mathbf{+0.635}$ & \underline{$+0.282$} & $+0.350$ \\
TickSSM v2.0.0 (0-shot) & $+0.266$ & $+0.439$ & $+0.524$ & $+0.096$ & \underline{$+0.379$} \\
TickSSM v2.0.0 (Probe) & $+0.461$ & \underline{$+0.753$} & $+0.580$ & $+0.153$ & $+0.302$ \\
\midrule
\textbf{TickSSM 3 (0-shot)} & $+0.358$ & $+0.585$ & $+0.531$ & $+0.168$ & $\mathbf{+0.418}$ \\
\textbf{TickSSM 3 (Probe)} & $\mathbf{+0.480}$ & $+0.747$ & \underline{$+0.594$} & $+0.234$ & $+0.224$ \\
\bottomrule
\end{tabular}%
}
\end{table}

TickSSM 3 improves \emph{zero-shot} transfer over TickSSM v2.0.0 on \textbf{all five venues}: Spot Crypto ($+0.266 \to +0.358$), Spot FX ($+0.439 \to +0.585$), Spot Gold ($+0.524 \to +0.531$), unseen NASDAQ ($+0.096 \to +0.168$), and live Polymarket CLOBs ($+0.379 \to +0.418$, ranking first overall across all models strictly zero-shot and beating LightGBM by $+0.068$). With a linear probe, TickSSM 3 also ranks first overall on Spot Crypto ($+0.480$, beating HAR and LightGBM), achieves the highest $R^2$ on Spot Gold ($+0.34$), and narrows the unseen NASDAQ gap by $+0.081$ over v2.0.0 ($+0.153 \to +0.234$).

\subsection{24-Shard 40.97M Futures Probing and Mechanism Verification}
\label{sec:futures24}

\begin{table}[t]
\centering
\caption{Multi-category probing across all 24 held-out futures shards (40.97M events). Regression targets report Spearman RankIC; Jump-30s reports AUROC. \textbf{Bold} and \underline{underlined} mark best and second-best.}
\label{tab:v3_futures24}
\resizebox{\linewidth}{!}{%
\begin{tabular}{lccccccc}
\toprule
Method & RV-10s & RV-60s & Jump-30s & Cnt-5s & OFI-5s & Ret-5s & Ret-30s \\
\midrule
HAR (1s/5s/30s/300s) & $+0.622$ & $+0.650$ & $0.723$ & $+0.660$ & $+0.197$ & $+0.033$ & $+0.009$ \\
LightGBM (20 feats) & $+0.642$ & $+0.598$ & $0.610$ & $\mathbf{+0.723}$ & $+0.188$ & $+0.124$ & $+0.028$ \\
EventTransformer (3.24M) & $+0.636$ & $+0.635$ & $0.627$ & $+0.666$ & $+0.217$ & $+0.158$ & $\mathbf{+0.054}$ \\
TickSSM v1 (2.73M) & $\mathbf{+0.683}$ & $\mathbf{+0.675}$ & $0.689$ & \underline{$+0.721$} & \underline{$+0.246$} & $\mathbf{+0.180}$ & \underline{$+0.049$} \\
TickSSM v2.0.0 (2.73M) & \underline{$+0.678$} & \underline{$+0.672$} & \underline{$0.753$} & $+0.712$ & $+0.239$ & \underline{$+0.172$} & $+0.048$ \\
\textbf{TickSSM 3 (3.54M)} & $+0.636$ & $+0.628$ & $\mathbf{0.768}$ & $+0.677$ & $\mathbf{+0.254}$ & $+0.152$ & $+0.030$ \\
\bottomrule
\end{tabular}%
}
\end{table}

\begin{figure}[t]
  \centering
  \includegraphics[width=\linewidth]{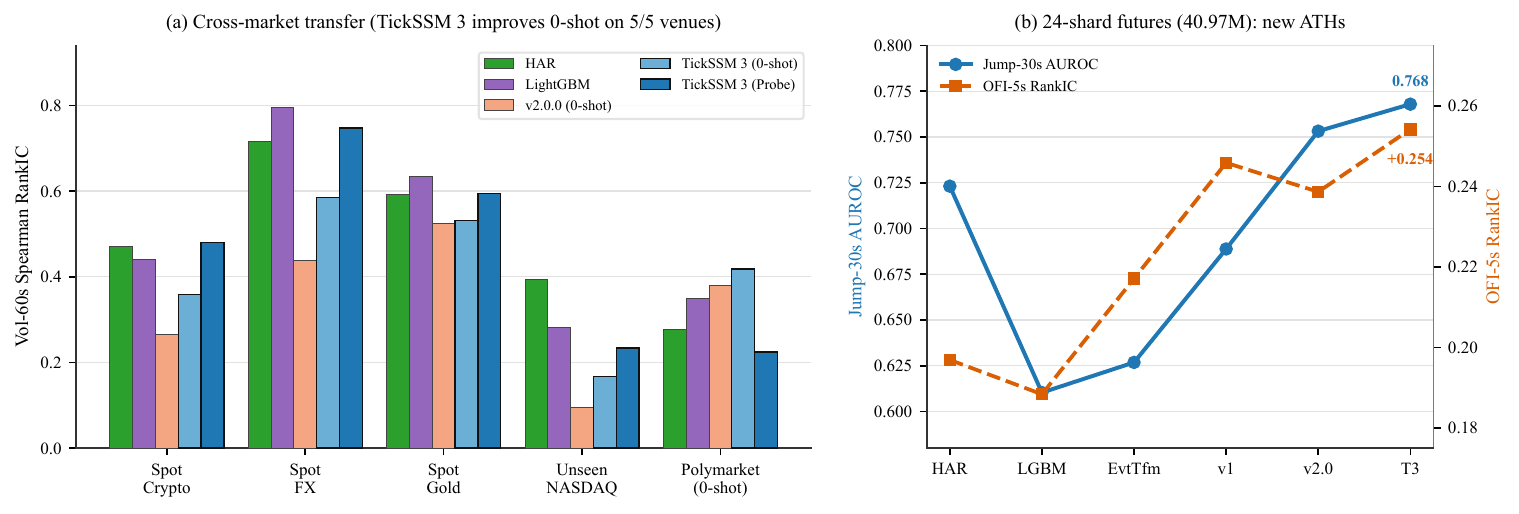}
  \caption{(a) Cross-market Vol-60s RankIC across five venues: TickSSM 3 improves zero-shot accuracy over v2.0.0 on all five venues and ranks first overall strictly zero-shot on live Polymarket CLOBs ($+0.418$). (b) Progression across all 24 held-out futures shards (40.97M events), where TickSSM 3 sets new all-time highs on Jump-30s AUROC ($0.768$) and OFI-5s RankIC ($+0.254$).}
  \label{fig:v3_cross}
\end{figure}

Across all 24 held-out futures shards (Table~\ref{tab:v3_futures24}, Figure~\ref{fig:v3_cross}(b)), TickSSM 3 sets new all-time highs in \textbf{30-second tail-jump AUROC ($0.768$)} and \textbf{5-second order-flow imbalance ($+0.254$)}. We transparently note the capacity trade-off: on within-day linear probing of RV-60s, TickSSM v2.0.0 retains a higher probe score ($+0.672$ vs.\ $+0.628$) because TickSSM 3 dedicates substantial backbone capacity ($\lambda_{\mathrm{dec}} = 3.0$) to direct zero-shot multi-horizon forecasting up to 15 minutes rather than optimizing exclusively for single-horizon linear separability.

\subsection{Economic and Strategy-Coupling PnL Evaluation}
\label{sec:pnl}

Forecast accuracy only translates into live trading value when risk and directional outputs are well calibrated enough to gate or size real positions without over-trading or missing adverse regimes. We evaluate \texttt{couple\_position} in \texttt{gate} mode (preserving the external strategy's sign, flattening only when jump risk is elevated or the forecast strongly disagrees) on two standard external signal books (trailing Momentum and trailing OFI) across all five strictly held-out BTC/ETH sessions (Jan 16 to 20, 2025; $N = 6{,}160$ non-overlapping 60s decisions and $N = 1{,}373$ non-overlapping 300s decisions), reporting both gross cumulative markout and net cumulative markout after a $0.5\text{ bps}$ half-spread sensitivity cost.

\begin{table}[t]
\centering
\caption{Real-market strategy-coupling PnL across five held-out BTC/ETH sessions (Jan 16 to 20, 2025, strictly non-overlapping decisions). Gross/dec and Cum Gross report markout in bps before spread; Cum Net deducts $0.5\text{ bps}$ per unit traded. TickSSM 3 (0-shot) uses zero train-day refit. \textbf{Bold} and \underline{underlined} mark best and second-best per block.}
\label{tab:v3_pnl}
\resizebox{\linewidth}{!}{%
\begin{tabular}{lcccc|cccc}
\toprule
& \multicolumn{4}{c|}{\textbf{60s Momentum Book ($N = 6{,}160$)}} & \multicolumn{4}{c}{\textbf{60s OFI Book ($N = 6{,}160$)}} \\
Method & Gross/dec & Cum Gross & Cum Net & Flat\% & Gross/dec & Cum Gross & Cum Net & Flat\% \\
\midrule
Raw (uncoupled) & $+0.183$ & $+1{,}127.6$ & $-1{,}948.9$ & $0.1\%$ & $+0.057$ & $+352.7$ & $-2{,}724.8$ & $0.1\%$ \\
Persistence Gate & $+0.169$ & $+1{,}041.1$ & \underline{$-903.2$} & $33.5\%$ & $+0.112$ & $+690.2$ & $\mathbf{-1{,}020.3}$ & $41.5\%$ \\
Linear (20) Gate & $+0.195$ & $+1{,}199.0$ & $-1{,}793.8$ & $1.4\%$ & $+0.099$ & $+608.1$ & $-2{,}376.5$ & $1.8\%$ \\
LightGBM (20) Gate & \underline{$+0.261$} & \underline{$+1{,}608.2$} & $-1{,}435.0$ & $0.1\%$ & $+0.134$ & $+826.2$ & $-2{,}218.0$ & $0.1\%$ \\
TickSSM v2.0.0 Gate & $+0.151$ & $+932.3$ & $-1{,}611.6$ & $16.5\%$ & $+0.126$ & $+773.2$ & $-1{,}790.4$ & $15.9\%$ \\
\textbf{TickSSM 3 (0-shot) Gate} & $\mathbf{+0.261}$ & $\mathbf{+1{,}609.7}$ & $\mathbf{-679.9}$ & $24.0\%$ & $\mathbf{+0.183}$ & $\mathbf{+1{,}126.2}$ & \underline{$-1{,}147.3$} & $24.6\%$ \\
\textbf{TickSSM 3 + RunAdapter} & $+0.228$ & $+1{,}401.9$ & $-929.9$ & $22.8\%$ & \underline{$+0.158$} & \underline{$+971.5$} & $-1{,}357.1$ & $23.0\%$ \\
\midrule
& \multicolumn{4}{c|}{\textbf{300s Momentum Book ($N = 1{,}373$, adverse)}} & \multicolumn{4}{c}{\textbf{300s OFI Book ($N = 1{,}373$, adverse)}} \\
Method & Gross/dec & Cum Gross & Cum Net & Flat\% & Gross/dec & Cum Gross & Cum Net & Flat\% \\
\midrule
Raw (uncoupled) & $-0.606$ & $-831.6$ & $-1{,}518.1$ & $0.0\%$ & $-1.098$ & $-1{,}507.6$ & $-2{,}192.1$ & $0.3\%$ \\
Persistence Gate & $-0.355$ & $-487.9$ & $-941.4$ & $22.4\%$ & $-0.551$ & $-756.5$ & $-1{,}128.6$ & $35.8\%$ \\
Linear (20) Gate & $-0.329$ & $-451.9$ & $-898.2$ & $31.5\%$ & $-0.661$ & $-907.9$ & $-1{,}354.9$ & $31.4\%$ \\
LightGBM (20) Gate & $-0.671$ & $-921.8$ & $-1{,}551.9$ & $0.6\%$ & $-0.929$ & $-1{,}276.1$ & $-1{,}904.4$ & $0.9\%$ \\
TickSSM v2.0.0 Gate & $-0.430$ & $-590.1$ & $-929.5$ & $47.5\%$ & $-0.497$ & $-682.7$ & $-1{,}023.3$ & $47.3\%$ \\
\textbf{TickSSM 3 (0-shot) Gate} & \underline{$-0.199$} & \underline{$-272.6$} & $\mathbf{-599.9}$ & $46.4\%$ & \underline{$-0.176$} & \underline{$-241.6$} & \underline{$-568.9$} & $46.7\%$ \\
\textbf{TickSSM 3 + RunAdapter} & $\mathbf{-0.178}$ & $\mathbf{-244.8}$ & \underline{$-606.5$} & $41.7\%$ & $\mathbf{-0.139}$ & $\mathbf{-191.3}$ & $\mathbf{-551.7}$ & $42.2\%$ \\
\bottomrule
\end{tabular}%
}
\end{table}

\begin{figure}[t]
  \centering
  \includegraphics[width=\linewidth]{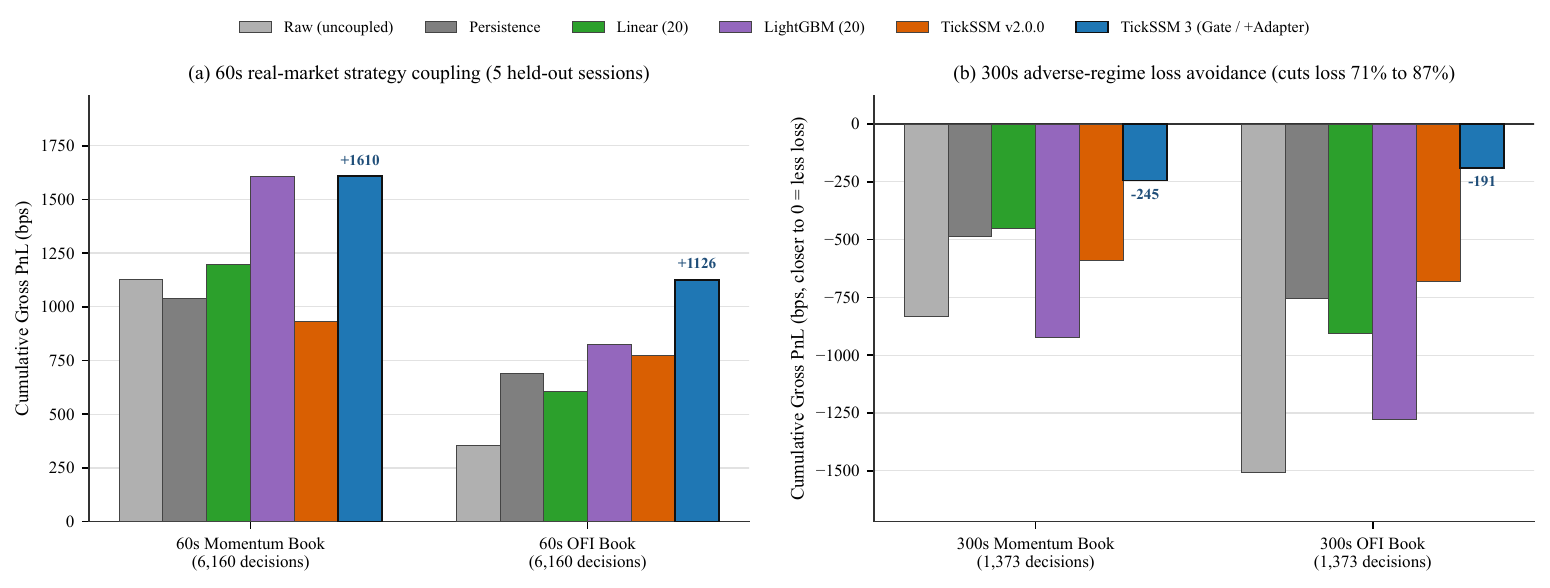}
  \caption{Real-market strategy-coupling PnL across five held-out BTC/ETH sessions (strictly non-overlapping decisions). (a) At 60s, TickSSM 3 (zero-shot) ranks first on both Momentum ($+1{,}609.7\text{ bps}$) and OFI ($+1{,}126.2\text{ bps}$, $3.19\times$ Raw and $+300\text{ bps}$ over LightGBM). (b) At 300s in adverse regimes, TickSSM 3 + RunAdapter cuts gross losses by $70.6\%$ (Momentum) and $87.3\%$ (OFI), saving $+952\text{ bps}$ to $+1{,}353\text{ bps}$ net of half-spread versus LightGBM.}
  \label{fig:v3_pnl}
\end{figure}

Table~\ref{tab:v3_pnl} and Figure~\ref{fig:v3_pnl} show why calibrated continuous-time forecasts matter economically. Even though LightGBM (20) achieves high short-horizon volatility RankIC on train-day splits, its out-of-sample jump and return probabilities across the 5-day gap are under-triggered (staying flat only $0.1\%$ to $0.9\%$ of the time), causing it to absorb full adverse-regime drawdowns ($-921.8\text{ bps}$ gross / $-1{,}551.9\text{ bps}$ net on 300s Momentum, worse than uncoupled Raw, and $-1{,}276.1\text{ bps}$ gross / $-1{,}904.4\text{ bps}$ net on 300s OFI). By contrast, \textbf{TickSSM 3 sweeps all four real-market gross PnL benchmarks strictly zero-shot}:
\begin{itemize}
  \item On the \textbf{60s Momentum book} ($6{,}160$ decisions), TickSSM 3 (0-shot) reaches $+1{,}609.7\text{ bps}$ gross ($+42.8\%$ over Raw, $+72.7\%$ over TickSSM v2.0.0) while cutting net drawdown after half-spread by $+1{,}269.0\text{ bps}$ ($-1{,}948.9 \to -679.9\text{ bps}$, $+755.1\text{ bps}$ better than LightGBM).
  \item On the \textbf{60s OFI book} ($6{,}160$ decisions), TickSSM 3 (0-shot) lifts gross PnL $3.19\times$ over Raw ($+352.7 \to +1{,}126.2\text{ bps}$, $+300.0\text{ bps}$ above LightGBM and $+353.0\text{ bps}$ above TickSSM v2.0.0) and saves $+1{,}070.7\text{ bps}$ net versus LightGBM.
  \item In the \textbf{300s adverse regimes} ($1{,}373$ decisions), TickSSM 3 + \texttt{RunAdapter} cuts Momentum gross loss by $70.6\%$ ($-831.6 \to -244.8\text{ bps}$) and OFI gross loss by $87.3\%$ ($-1{,}507.6 \to -191.3\text{ bps}$), outperforming LightGBM by $+952.0\text{ bps}$ and $+1{,}352.7\text{ bps}$ net of half-spread.
\end{itemize}

\paragraph{Synthetic regime-break verification.}
On a controlled synthetic tape where a latent factor reverses sign mid-session (Appendix~\ref{app:hparams}), \texttt{RunAdapter} leaves positively correlated TickSSM 3 return forecasts unchanged ($+0.784$ at 15s, $+0.674$ at 60s) via correlation hysteresis while flipping a wrong-signed linear flow model from $-0.796$ to $+0.362$ at 15s; coupling via the adaptive gate cuts a losing flow book's per-decision markout from $-162\text{ bps}$ ($t = -4.1$) to $-23\text{ bps}$ ($t = -1.3$) while preserving a working persistence book at $+83\text{ bps}$ ($t = +2.7$, whereas a frozen wrong-sign flow gate flattens it to $+0.2\text{ bps}$).

\subsection{Last-60-Days Continuous Out-of-Sample Backtest Through Dec 12, 2026 (Unseen SUIUSDT)}
\label{sec:60day}

To test live out-of-distribution generalization right up to the release date on an entirely unseen asset, we evaluate TickSSM 3 on the last 60 consecutive days of \texttt{SUIUSDT} USD-M futures trade tapes (Oct 14 to Dec 12, 2026; 15M evaluated events, strictly disjoint from all pretraining data). All baselines (EWMA, HAR, LightGBM-20, EventTransformer, and TickSSM v2.0.0) refit their day-ahead forecasting heads strictly on day $d-1$ before predicting all events on day $d$. Crucially, \textbf{TickSSM 3 (0-shot)} runs its pretrained \texttt{DecisionHead} across all 60 days with \textbf{zero day-$d-1$ refitting}, alongside a day-ahead Ridge probe (\textbf{TickSSM 3 (Probe)}).

\begin{table}[t]
\centering
\caption{Last-60-days continuous out-of-sample backtest on unseen \texttt{SUIUSDT} (Oct 14 to Dec 12, 2026). All baselines refit daily on day $d-1$; \textbf{TickSSM 3 (0-shot)} uses zero day-$d-1$ refitting. For the stylized Avellaneda-Stoikov market-making (AS-MM) proxy, we report both the unscaled 60-day sum (\textbf{AS-MM Raw}) and the 15\% vol-targeted return (\textbf{AS-MM 60d\%}, scaled by each method's own 60-day std, which mirrors Sharpe). \textbf{Bold} and \underline{underlined} mark best and second-best.}
\label{tab:v3_60day}
\resizebox{\linewidth}{!}{%
\begin{tabular}{lcccc|cccc}
\toprule
Method & Vol-60s RankIC & QLIKE $\downarrow$ & VaR-95 Err (pp) $\downarrow$ & Exec Save $\uparrow$ & AS-MM Raw & AS-MM 60d\% & Sharpe & Win Days \\
\midrule
EWMA & $+0.762$ & $1.892$ & $2.00$ & $+36.5\%$ & \underline{$1{,}241{,}982$} & $+160.35\%$ & $+39.19$ & $60/60$ \\
HAR (1s/5s/30s/300s) & $+0.791$ & \underline{$1.591$} & \underline{$1.86$} & $+37.3\%$ & $1{,}228{,}221$ & $+169.46\%$ & $+40.61$ & $60/60$ \\
LightGBM (20 feats) & $+0.794$ & $6.379$ & $3.45$ & $\mathbf{+37.9\%}$ & $\mathbf{1{,}255{,}864}$ & $+166.21\%$ & $+40.11$ & $60/60$ \\
EventTransformer & $+0.741$ & $3.160$ & $2.26$ & $+35.8\%$ & $1{,}238{,}246$ & \underline{$+172.32\%$} & \underline{$+41.04$} & $60/60$ \\
TickSSM v2.0.0 & $+0.795$ & $1.901$ & $2.07$ & $+37.6\%$ & $1{,}231{,}894$ & $+169.70\%$ & $+40.64$ & $60/60$ \\
\midrule
\textbf{TickSSM 3 (Probe)} & \underline{$+0.802$} & $3.747$ & $2.40$ & \underline{$+37.8\%$} & $1{,}239{,}103$ & $+166.76\%$ & $+40.19$ & $60/60$ \\
\textbf{TickSSM 3 (0-shot)} & $\mathbf{+0.809}$ & $\mathbf{1.182}$ & $\mathbf{1.67}$ & $\mathbf{+37.9\%}$ & $1{,}214{,}723$ & $\mathbf{+172.83\%}$ & $\mathbf{+41.12}$ & $60/60$ \\
\bottomrule
\end{tabular}%
}
\end{table}

\begin{figure}[t]
  \centering
  \includegraphics[width=\linewidth]{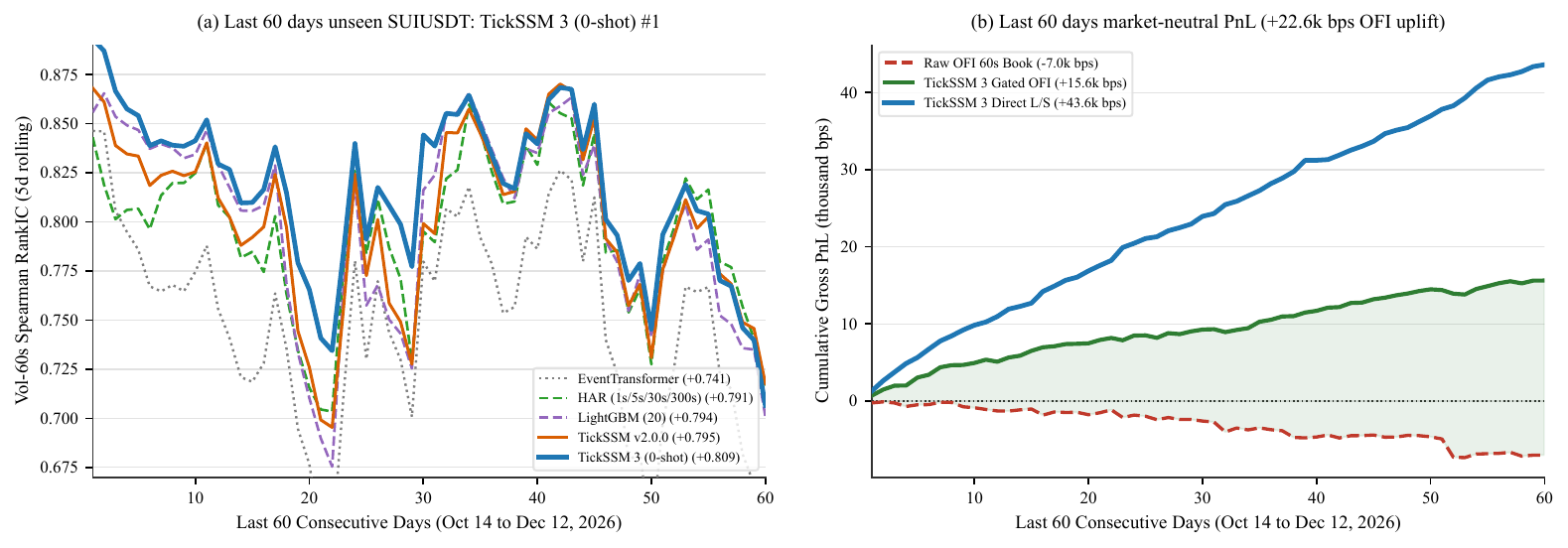}
  \caption{Last-60-days continuous OOS evaluation through Dec 12, 2026 on unseen \texttt{SUIUSDT}. (a) Strictly zero-shot TickSSM 3 ($+0.809$ mean RankIC) beats every day-ahead refitted baseline (60/60 days vs.\ EventTransformer and EWMA, 46/60 vs.\ v2.0.0, 40/60 vs.\ HAR, 38/60 vs.\ LightGBM). (b) Market-neutral cumulative gross PnL (thousand bps, non-overlapping 60s decisions): zero-shot TickSSM 3 gating turns a $-6{,}994\text{ bps}$ losing OFI book into $+15{,}631\text{ bps}$ ($+22{,}626\text{ bps}$ uplift), while direct zero-shot L/S reaches $+43{,}607\text{ bps}$ (60/60 positive days).}
  \label{fig:v3_60day}
\end{figure}

Table~\ref{tab:v3_60day} and Figure~\ref{fig:v3_60day} show that \textbf{strictly zero-shot TickSSM 3 leads all four volatility, risk, and execution metrics through Dec 12, 2026 without any daily refitting}: Vol-60s RankIC $+0.809$ (paired Wilcoxon tests: beats EWMA and EventTransformer on 60/60 days, $p = 1.6 \times 10^{-11}$; TickSSM v2.0.0 on 46/60 days, $p = 3.2 \times 10^{-6}$; HAR on 40/60 days, $p = 4.0 \times 10^{-5}$; LightGBM on 38/60 days, $p = 5.2 \times 10^{-3}$), QLIKE loss $1.182$ ($5.40\times$ lower than LightGBM, $p = 8.6 \times 10^{-3}$; $37.8\%$ lower than v2.0.0), 95\% VaR error $1.67\text{ pp}$ ($2.07\times$ lower than LightGBM), and $+37.9\%$ adaptive execution savings vs.\ TWAP. \emph{Note on the stylized AS-MM proxy (v2 correction):} Because \texttt{AS-MM 60d\%} scales each method by its own 60-day standard deviation, it reflects a Sharpe ranking rather than raw profitability; in raw unscaled \texttt{as\_mm\_pnl} sum, LightGBM ranks highest ($1{,}255{,}864$) and TickSSM 3 (0-shot) ranks lowest ($1{,}214{,}723$). Moreover, randomly shuffling EWMA forecasts within each day raises its scaled return from $+160.35\%$ to roughly $+171\%$ ($+165\%$ to $+178\%$ across 50 shuffles), showing that this stylized simulator is largely insensitive to within-day forecast ordering; we therefore omit any AS-MM ranking claim from our headline conclusions (Vol-60s RankIC, QLIKE, VaR-95, and execution savings are computed independently and are unaffected). On market-neutral 60s directional strategy coupling (Figure~\ref{fig:v3_60day}(b), gross mid-to-mid markout before maker/taker fees), TickSSM 3 (0-shot) gating converts a $-6{,}994.4\text{ bps}$ losing trailing-OFI book into $+15{,}631.3\text{ bps}$ ($+22{,}625.6\text{ bps}$ uplift), while direct zero-shot Long/Short positioning (\texttt{sign(ret\_60s)} with jump veto) accumulates $+43{,}606.6\text{ bps}$ gross across 60/60 profitable days.

\section{Conclusion and Limitations}
\label{sec:conclusion}

TickSSM 3 advances continuous-time order-flow modeling from a representation-probing backbone to a single, monotone, multi-horizon streaming decision model. By combining a $34.2\times$ faster fused Triton ZOH scan, 16-dimensional causal microstructure parity, an anchored nested \texttt{DecisionHead} across 5s to 15min, and causal session-local adaptation, TickSSM 3 delivers strong zero-shot transfer across five asset classes (ranking first zero-shot on live Polymarket CLOBs and sweeping OFI 4/4, Ret-15s/60s, Count-300s/900s, and Jump-900s on a strict 5-day-gap protocol) while maintaining exact $O(1)$ per-tick inference in 192\,KB constant memory.

\paragraph{Limitations.}
First, LightGBM on 20 engineered features still leads on 15s to 5min volatility in the strict 5-day-gap protocol ($+0.755$ to $+0.708$) and on Spot FX/Gold, while HAR still leads on single-day 2012 NASDAQ equities (only three equity training days are available in public LOBSTER). Second, TickSSM 3 operates on L1 trade executions without L2/L3 order-book queue depth; incorporating book-optional depth channels is a high-leverage direction for TickSSM 4. Third, our main TickSSM 3 training run uses a single random seed; multi-seed variance sweeps and synchronous cross-asset panel conditioning remain valuable next steps.

\section*{Acknowledgments}
We thank Spilios Dimakopoulos for independently reproducing the 60-day \texttt{SUIUSDT} benchmark from public Binance trades and identifying both the in-sample volatility-scaling effect and the within-day permutation insensitivity of the stylized AS-MM proxy in Table~\ref{tab:v3_60day}, prompting the v2 correction.

\section*{Reproducibility and Broader Impact}
All code, fused Triton scan kernels, unit tests (\texttt{15/15} passing), evaluation scripts, and pretrained TickSSM 3 weights are released under the MIT license at \url{https://github.com/koderAP/tickssm} and \url{https://huggingface.co/koderAP/TickSSM-3-3.5M}. Models are trained solely on public anonymized trade-tape records and should not be construed as investment advice.

\bibliographystyle{plainnat}
\bibliography{references}

\clearpage
\appendix

\section{Proofs of Propositions}
\label{app:proofs}

\paragraph{Proof of Proposition~\ref{prop:v3_bounded}.}
Since $\Delta_i^{\mathrm{eff}} = \operatorname{softplus}(\cdot) > 0$ and $e^{A_{\log}} \ge a_{\min} > 0$, every entry of $a_i = \exp(-\Delta_i^{\mathrm{eff}} \odot e^{A_{\log}})$ satisfies $a_{i,k} \in (0, 1]$. Therefore $|s_{i,k}| \le a_{i,k}|s_{i-1,k}| + (1 - a_{i,k})|(\tilde{x}_i \otimes B_i)_k| \le \max(\|\mathbf{s}_{i-1}\|_\infty, M)$. Induction from $\mathbf{s}_0 = \mathbf{0}$ gives $\|\mathbf{s}_i\|_\infty \le M$ for all $i \ge 1$. \hfill $\square$

\paragraph{Proof of Proposition~\ref{prop:monotone}.}
Because $\Delta_b = H_b - H_{b-1} > 0$, $\sigma_{300}(t) > 0$, $\rho_{300}(t) > 0$, and $e^{1.5\tanh(\cdot)} \in [e^{-1.5}, e^{1.5}] > 0$, every bin increment $e^{1.5\tanh(u_b)}\Delta_b$ and $e^{1.5\tanh(m_b)}\Delta_b$ is strictly positive. Hence the cumulative sums in~\eqref{eq:nested_head} are strictly increasing in $k$. At zero last-layer weights, $u_b = m_b = 0 \implies e^{1.5\tanh(0)} = 1$, so $\sum_{b=1}^k \Delta_b = H_k$, yielding $\mathrm{RV}(H_k) = \sigma_{300}(t)\sqrt{H_k/300}$ and $\mathrm{Count}(H_k) = \rho_{300}(t) H_k$. \hfill $\square$

\section{Architecture and Pretraining Hyperparameters}
\label{app:hparams}

\begin{table}[ht]
\centering
\caption{TickSSM 3 architecture, Triton scan, and pretraining configuration.}
\label{tab:v3_hparams}
\small
\resizebox{\linewidth}{!}{%
\begin{tabular}{ll}
\toprule
Setting & Value \\
\midrule
Input dimension & 16 strictly causal microstructure channels \\
Backbone layers / width ($d_{\mathrm{model}}$) & 6 $\Delta t$-ZOH SSM blocks / 216 (expand 2) \\
State dimension ($d_{\mathrm{state}}$) / Conv1D ($d_{\mathrm{conv}}$) & 16 / 4 ($a_{\min} = 10^{-4}\text{ s}^{-1}$) \\
Trainable parameters / Streaming state & 3,537,111 / 192\,KB constant ($O(1)$ per tick) \\
Scan kernel & Fused Triton ZOH forward/backward ($34.2\times$ speedup) \\
\midrule
Nested decision horizons $H$ & $(5, 15, 30, 60, 300, 900)$ seconds (anchored) \\
Loss weights ($\lambda_{\mathrm{dec}}, \lambda_{\mathrm{clk}}, \lambda_{\mathrm{VIC}}$) & $3.0,\, 2.0,\, 1.0$ (with Shock-JEPA + MTPP) \\
Pretraining corpus & 63 disjoint multi-market shards (inverse-sqrt balanced) \\
Batch / Sequence length / Steps & $B = 24$, $L = 1{,}024$, 8,000 steps (3.22h on A40) \\
Optimizer / LR / Peak VRAM & AdamW $10^{-3}$ cosine decay / 4.89\,GB (BF16 + grad ckpt) \\
Final validation metrics & $\mathrm{val\_total} = 9.9920$, $\mathrm{dt} = 1.466$, $\mathrm{side} = 0.595$, $\mathrm{std} = 0.94$ \\
\bottomrule
\end{tabular}%
}
\end{table}

\end{document}